\documentclass[11pt]{article}
\usepackage[a4paper,hmargin=26mm,vmargin=22mm]{geometry}
\usepackage{amsmath,amssymb,amsthm}
\usepackage[hidelinks,pdfauthor={Runze Yu and Zhiyuan Wang},pdftitle={Argument Legendre fiducials for Weyl--Heisenberg SICs}]{hyperref}
\newtheorem{theorem}{Theorem}
\newtheorem{lemma}[theorem]{Lemma}
\newtheorem{proposition}[theorem]{Proposition}
\newcommand{\Fp}{\mathbb F_p}
\newcommand{\ii}{\mathrm i}
\newcommand{\ind}{\mathbf 1}
\newcommand{\Rea}{\operatorname{Re}}
\newcommand{\tr}{a_p}
\title{Argument Legendre fiducials for\\ Weyl--Heisenberg SICs}
\author{Runze Yu\\[-1pt]
 {\small\href{https://orcid.org/0009-0002-8956-2984}{ORCID: 0009-0002-8956-2984}}
 \and Zhiyuan Wang\\[-1pt]
 {\small\href{https://orcid.org/0009-0006-2040-1890}{ORCID: 0009-0006-2040-1890}}}
\date{Revised manuscript, 4 December 2026}
\begin{document}
\maketitle
\begin{abstract}
Khatirinejad conjectured that an argument Legendre fiducial for a Weyl--Heisenberg symmetric informationally complete measurement exists in odd prime dimension \(p\) exactly when \(p=3,7,19\). The three positive cases were known. We prove the exclusion of the remaining primes by varying one shift in the quartic fiducial equations. Each shift gives a quadratic character sum, and a change of variable identifies this sum, up to an additive constant, with the Frobenius trace of a Legendre elliptic curve. At a remaining candidate prime \(p>7\), a fiducial would force every trace in the square-parameter family to have absolute value four. A trace-counting theorem of Griffin, Ono, Saikia and Tsai supplies a trace of twelve at the remaining candidate primes \(p\ge43\). At \(p=11\) the sign of the character sum gives the obstruction.
\end{abstract}

\section{The conjecture and the shifts in its proof}
Let \(p\) be an odd prime and index the standard basis of \(\mathbb C^p\) by the field \(\Fp=\mathbb Z/p\mathbb Z\). Put \(\omega=\exp(2\pi\ii/p)\) and define \(Xe_j=e_{j+1}\), \(Ze_j=\omega^j e_j\). A unit vector \(z\) is a Weyl--Heisenberg SIC fiducial if
\begin{equation}
 |\langle z,X^aZ^b z\rangle|^2=\frac1{p+1}
 \quad\text{for every }(a,b)\ne(0,0).                              \label{eq:sic}
\end{equation}
The \(p^2\) translates \(X^aZ^b z\) then span equiangular lines. Let \(\chi(j)\) be \(1\) on nonzero squares, \(-1\) on nonsquares, and \(0\) at zero. In Khatirinejad's terminology \cite[Definition~4.1]{K}, an \emph{argument Legendre} fiducial has the form
\begin{equation}
 z_0=B,\qquad z_j=A\exp(\ii\theta\chi(j))\quad(j\ne0),
 \qquad A,B,\theta\in\mathbb R .                                    \label{eq:AL}
\end{equation}
Thus the noncentral coordinates have a common modulus and just two possible phases.
\begin{theorem}\label{th:main}
An argument Legendre Weyl--Heisenberg SIC fiducial exists in odd prime dimension \(p\) if and only if \(p\in\{3,7,19\}\).
\end{theorem}
Khatirinejad formulated this conjecture just before Theorem~4.4 of \cite{K}. Among primes \(p\equiv3\pmod4\), his quartic test with four consecutive arguments of \(\chi\) restricts the possible exceptions to a set of relative density zero. He also considered a second shift \cite[Appendix~B]{K}.

Bengtsson and Grassl exhibited a two-phase Legendre vector solving their \(X\)-overlap equation for every prime \(p\equiv3\pmod4\) \cite[Proposition~2]{BG}. This equation prescribes the phases as well as the moduli of the overlaps with the cyclic shifts \(X^a\). Their choice of coordinate moduli already fixes the overlaps with \(Z^b\) \cite[eqs.~(6)--(8)]{BG}. What extra restriction comes from the mixed displacements \(XZ^b\)? We use the quartic Fourier formulation of the SIC equations \cite[Theorem~2.2]{K}, also given in \cite[eqs.~(14)--(15)]{BG}. Fixing the Weyl shift \(X\) and varying the Fourier lag \(r\) gives a family of signed trace identities. The parameters \(r^2\) exhaust the nonzero squares other than \(1\), so one elliptic curve with the wrong trace rules out the Legendre vector.

A companion \href{https://doi.org/10.5281/zenodo.24738626}{Lean~4 supplement (Zenodo, doi:10.5281/zenodo.24738626)} checks the four exceptional-row coefficients and their sum in Section~\ref{sec:chars}, the scalar factorization and sign bound there, the algebraic substitution in Section~\ref{sec:curves}, and the signed calculation at \(p=11\) in Section~\ref{sec:forbidden}. We give the derivations in the text.

\section{Reducing the primes and fixing the two phases}
First suppose \(p\equiv1\pmod4\). Then \(\chi(-1)=1\), so \(\Pi e_j=e_{-j}\) fixes \(z\). In the convention \(D_{a,b}e_j=\omega^{b(j+a/2)}e_{j+a}\), we have \(\Pi D_{a,b}\Pi=D_{a,b}^*\). Thus every overlap \(\langle z,D_{a,b}z\rangle\) is real. Summing \(D_{a,b}e_j\) first over \(b\) leaves just \(a=-2j\), giving \(\sum_{a,b}D_{a,b}=p\Pi\). If \(z\) satisfied \eqref{eq:sic}, its expectation in this identity would give \(p=1+m/\sqrt{p+1}\) for an integer \(m\), the sum of the nontrivial overlap signs. This is impossible: an integer \(n=\sqrt{p+1}\) would give \(p=(n-1)(n+1)\), possible only for \(p=3\).

Now suppose \(p\equiv3\pmod4\). Khatirinejad's reduction following Theorem~4.4 and in Appendix~B of \cite{K} implies that a candidate \(p>7\) satisfies \(p\equiv11\) or \(19\pmod{24}\). Both give \(p\equiv3\pmod8\). Throughout the next two sections take \(p>7\) in this last class and write
\[
                s=\sqrt{p+1},\qquad \delta=s+1,\qquad k=\sqrt{s+2}.
\]
For \(b\ne0\), the overlap \(\langle z,Z^b z\rangle\) is \(B^2-A^2\), since \(\sum_{j\ne0}\omega^{bj}=-1\). Its absolute value is \(1/s\), while \(B^2+(p-1)A^2=1\). The negative choice would give \(pB^2=1-(p-1)/s<0\). Therefore
\[
 A^2=(1-1/s)/p,\qquad B^2=(1+(p-1)/s)/p,\qquad B^2/A^2=s+2.
\]
An overall sign and a change \(\theta\mapsto\theta+\pi\) if needed let us take \(A,B>0\). Write \(V=z/A\), with \(V_0=k\) and \(V_j=c+\ii v\chi(j)\) for \(j\ne0\), where \(c=\cos\theta,\ v=\sin\theta\). In particular \(V_{-j}=\overline{V_j}\).

We derive the phase value of \cite[Proposition~4.2]{K} using an orthogonal projection. For \(d\ne0\) put \(h_d(x)=\overline{V_x}V_{x+d}\). Its Fourier transform has constant modulus by \eqref{eq:sic}, so its autocorrelation vanishes at every nonzero lag, by the Fourier inversion written out in \eqref{eq:autocorrelation}. Set \(m=(p-1)/2\) and form the \(p\times(m+1)\) matrix \(F\) with columns
\[
                  f_t(j)=V_{j-t}V_{j+t},\qquad 0\le t\le m.
\]
For distinct \(t,u\), take \(d=t-u,\ r=t+u\) in \(\Fp\). Both are nonzero. Reindexing at \(x=j-t\) shows that \(\langle f_t,f_u\rangle=\sum_x h_d(x)\overline{h_d(x+r)}=0\). The squared norms are \(k^4+p-1=2\delta^2\) for \(f_0\) and \(2k^2+p-2=\delta^2\) for each other column. Thus the Gram matrix and the orthogonal projector onto the column space are
\begin{equation}
 \begin{aligned}
 F^*F&=\delta^2\operatorname{diag}(2,1,\ldots,1),\\
 P=F(F^*F)^{-1}F^*&=\frac{f_0 f_0^*}{2\delta^2}
                 +\frac1{\delta^2}\sum_{t=1}^m f_t f_t^* .
 \end{aligned}                                                     \label{eq:proj}
\end{equation}
The row of \(F\) at \(j=0\) is \((k^2,1,\ldots,1)\), since \(V_{-t}=\overline{V_t}\). This row determines whether the first basis vector lies in the column space. Using \(P^*=P=P^2\) gives
\begin{equation}
 \langle e_0,Pe_0\rangle=\frac{k^4+2m}{2\delta^2}=1,\qquad
 \|(I-P)e_0\|^2=1-\langle e_0,Pe_0\rangle=0 .                    \label{eq:residual}
\end{equation}
Consequently \(Pe_0=e_0\). At coordinate \(a\ne0\), the right side is zero, so \eqref{eq:proj} gives \(k^2 V_a^2+2\sum_{t=1}^m V_{a-t}V_{a+t}=0\). In the convolution at \(2a\) the term at \(a\) occurs once and the other terms occur in pairs \(a-t,a+t\). Since \(k^2-1=\delta\), this gives
\begin{equation}
               (V*V)(2a)=-\delta V_a^2, \qquad
               (V*V)(h)=\sum_j V_jV_{h-j}.                          \label{eq:conv}
\end{equation}
If \(v=0\), then \(c=\pm1\) and \eqref{eq:conv} gives \(p-2+\delta=2k\) in absolute value, whereas \(p-2+\delta=k^2(s-1)>2k\). For \(v\ne0\), write \(V_j=c+\ii v\chi(j)+(k-c)\ind_{j=0}\). In the imaginary part of the convolution, the constant times character terms sum to zero. The two central corrections give \(2(k-c)v\chi(2a)=-2\delta cv\chi(a)\). Since \(\chi(2)=-1\) for \(p\equiv3\pmod8\), \(k-c=\delta c\), so \(c=1/k\).

\section{The character sum forced by each lag}\label{sec:chars}
Rescale once more, \(Y=kV\), and put \(w=\ii k\sin\theta\). The phase just found gives
\begin{equation}
 Y_j=1+w\chi(j)-w^2\ind_{j=0},\qquad
 \bar w=-w,\quad w^2=-(s+1),\quad w^4+2w^2=p .                    \label{eq:scaled}
\end{equation}
Indeed \(1-w^2=k^2=Y_0\). The correction at zero is important because a translated coordinate can hit zero at four different positions.

Fix \(h_x=\bar Y_xY_{x+1}\) and \(\widehat h(b)=\sum_x h_x\omega^{-bx}\). With the inner product linear in the second argument, \(\langle z,XZ^b z\rangle=\sum_x\bar z_{x+1}z_x\omega^{bx}\), so \(|\widehat h(b)|^2\) is independent of \(b\). Expanding the square and using \(\sum_b\omega^{bm}=p\ind_{m=0}\), we get for each \(r\ne0\)
\begin{equation}
 G_r=\sum_x h_x\bar h_{x+r}
 =\sum_x\bar Y_xY_{x+1}Y_{x+r}\bar Y_{x+r+1}
 =\frac1p\sum_b|\widehat h(b)|^2\omega^{-br}=0.                     \label{eq:autocorrelation}
\end{equation}
Take \(r\notin\{0,1,-1\}\), so the four offsets in the product are distinct. Define
\[
 T_r=\sum_x\chi\bigl(x(x+1)(x+r)(x+r+1)\bigr),\quad
 R=\chi(r),\quad U=\chi(r+1),\quad V'=\chi(r-1).
\]
\begin{lemma}\label{lem:quartic}
Let \(p>7\) with \(p\equiv3\pmod8\). If an argument Legendre fiducial exists, then for every \(r\notin\{0,1,-1\}\) we have
\[
              1+T_r=M_r,\qquad M_r=2\bigl((1-R)V'-(1+R)U\bigr).
\]
In particular \(|1+T_r|=4\).
\end{lemma}
\begin{proof}
First use \(1+w\chi(j)\) at every position in \eqref{eq:autocorrelation}, temporarily omitting the correction at zero. The four signs on \(w\) are \((-1,1,1,-1)\). Odd powers have zero real part. For two distinct offsets \(a,b\), one has \(\sum_x\chi(x+a)\chi(x+b)=-1\): except at \(x=-b\), the product equals \(\chi((x+a)/(x+b))\), whose argument runs through \(\Fp\setminus\{1\}\). The six products of pairs of signs sum to \(-2\). The terms of degrees \(0,2,4\) therefore contribute \(p,2w^2,w^4T_r\).

At each exceptional \(x\) the missing contribution is \(-w^2\) times the other three factors. At \(x=0\), for example, those factors are \((1+w)(1+wR)(1-wU)\). Using \(\chi(-1)=-1\) at the other positions gives the coefficients below.
\[
\begin{array}{c|c|c}
 x & \text{coefficients of }w\text{ in the three factors, up to order}
   & [w^2]\text{ in their product}\\ \hline
 0      & 1,\ R,\ -U     & R-U-RU\\
 -r-1   & -1,\ -R,\ U    & R-U-RU\\
 -1     & 1,\ V',\ -R    & V'-R-RV'\\
 -r     & -1,\ -V',\ R   & V'-R-RV'
\end{array}
\]
The entries occur twice each, so their sum is \(M_r\). Each triple also contributes its constant term 1. Thus \(\Rea G_r=p+2w^2+w^4T_r-4w^2-w^4M_r=w^4(1+T_r-M_r)\) by \eqref{eq:scaled}. Since \(w\ne0\), the identity follows. For \(R=1\) its right side is \(-4U\), and for \(R=-1\) it is \(4V'\).
\end{proof}

\section{From a character sum to a point count}\label{sec:curves}
For \(\lambda\in\Fp\setminus\{0,1\}\) the Legendre curve \(E_\lambda\) has equation \(y^2=t(t-1)(t-\lambda)\). Its three roots are distinct, and its smooth projective model has one point at infinity. For each \(t\) there are \(1+\chi(t(t-1)(t-\lambda))\) choices for \(y\). Thus its Frobenius trace, defined by \(\tr(E_\lambda)=p+1-\#E_\lambda(\Fp)\), satisfies
\begin{equation}
          \tr(E_\lambda)=-\sum_{t\in\Fp}\chi(t(t-1)(t-\lambda)).
                                                                    \label{eq:trace}
\end{equation}
\begin{lemma}\label{lem:trace}
If \(p\equiv3\pmod4\) and \(r\notin\{0,1,-1\}\), then \(\tr(E_{r^2})=1+T_r\).
\end{lemma}
\begin{proof}
The quartic has roots \(0,-1,-r,-r-1\). Sending these to \(\infty,r^2,1,0\), respectively, converts it to a cubic with Legendre parameter \(r^2\). Explicitly, for \(x\ne0\) set
\[
 t=-\frac{r(x+r+1)}{x},\quad
 t-1=-\frac{(r+1)(x+r)}{x},\quad
 t-r^2=-\frac{r(r+1)(x+1)}{x}.
\]
Multiplying gives
\[
 t(t-1)(t-r^2)=
 -\left(\frac{r(r+1)}{x^2}\right)^2 x(x+1)(x+r)(x+r+1).
\]
The square factor is nonzero. Since \(\chi(-1)=-1\), the cubic character on the left is the negative of the quartic character on the right. As \(x\) traverses \(\Fp^\times\), \(t\) traverses \(\Fp\setminus\{-r\}\) once, with inverse \(x=-r(r+1)/(t+r)\). The omitted \(x=0\) has quartic character zero, whereas the missing \(t=-r\) gives \(-r^2(r+1)^2\), of character \(-1\). It follows that the full cubic character sum is \(-T_r-1\). Applying \eqref{eq:trace} proves the claim.
\end{proof}
The parameters \(r^2\) run through every nonzero square other than 1: each such \(\lambda\) has two roots, and neither is \(0,1,-1\). Lemmas~\ref{lem:quartic} and \ref{lem:trace} therefore require \(|\tr(E_\lambda)|=4\) throughout this family at every remaining candidate prime \(p>7\).

\paragraph{A worked example in dimension 43.}
Take \(r=5\), so \(\lambda=25\). Directly evaluating the quartic character at the 43 field elements gives 25 values \(+1\), 14 values \(-1\), and four zeros. Hence \(T_5=11\). On \(E_{25}\), the cubic character has 14 positive values, 26 negative values, and three zeros, giving \(1+2\cdot14+3=32\) rational points. The trace is \(44-32=12=1+T_5\). On the SIC side \(5\) is a nonsquare and \(4\) is a square modulo 43, so \(M_5=4\). This one shift already rules out an argument Legendre fiducial in dimension 43.

\section{A forbidden trace at every remaining large prime}\label{sec:forbidden}
\paragraph{Why the threshold is \(43\).}
The square parameter has a geometric consequence. Let \(p\equiv3\pmod4\) and \(\lambda=r^2\ne0,1\). All three roots \(0,1,\lambda\) of the cubic give rational points of order two. One of these points is twice a rational point of order four. To see this, take \(e=1\) if \(1-\lambda\) is a square and \(e=\lambda\) otherwise. Since \(\chi(-1)=-1\), both differences \(e-e_1,e-e_2\) from the other two roots are squares. Write them as \(u^2,v^2\). The line \(y=(u+v)(t-e)\) meets the cubic at \((e,0)\) and is tangent at \(t=e+uv\): after removing the factor \(t-e\), the intersection equation is \((t-e-uv)^2=0\). The elliptic curve group law therefore gives \(2Q=(e,0)\) at the tangency point \(Q\). Together with another rational point of order two, \(Q\) generates a subgroup of order eight. Hence
\[
     8\mid\#E_\lambda(\Fp),\qquad \tr(E_\lambda)\equiv p+1\pmod8 .
\]
For candidate primes \(p>7\) this congruence restricts the trace to \(4\bmod 8\). At \(p=11,19\), Hasse's bound \(|\tr(E_\lambda)|\le 2\sqrt p<12\) leaves only \(-4\) and \(4\). Once \(p>36\), the Hasse interval also contains \(12\). The first candidate prime in that range is \(43\). To turn the larger interval into an obstruction we need a square parameter that actually attains \(12\).
\begin{proposition}\label{prop:twelve}
For every prime \(p\equiv3\pmod8\) with \(p\ge43\), some \(r\notin\{0,1,-1\}\) satisfies \(\tr(E_{r^2})=12\).
\end{proposition}
\begin{proof}
We use the trace count of Griffin, Ono, Saikia and Tsai \cite[Theorems~3(1) and~6, preprint version]{GOST}. In the case needed here, \(p\ge7\) is prime, \(p\equiv3\pmod4\), and \(t\) is a nonzero integer with \(|t|<2\sqrt p\) and \(t\equiv p+1\pmod8\). The number of distinct \(j\)-invariants represented by curves \(E_{r^2}\) of trace \(t\), \(r\ne0,\pm1\), equals the Hurwitz class number \(H((4p-t^2)/4)\) in their convention. Several parameters may represent the same invariant. Positivity of this count suffices to produce one parameter of the specified trace.

At \(p\equiv3\pmod8\) the residue condition is \(t\equiv4\pmod8\). The integer \(12\) is the first positive choice above 4, and \(12<2\sqrt p\) for \(p>36\). The class number at \(t=12\) is \(H(p-36)\). To see its positivity, recall that it counts classes of positive definite binary quadratic forms of discriminant \(36-p\) with positive weights. One such integral form is
\[
                   X^2+XY+\frac{p-35}{4}Y^2 .
\]
The last coefficient is a positive integer, the leading coefficient is 1, and the discriminant is \(1-(p-35)=36-p<0\). Its class contributes positive weight. In the dimension-\(43\) example the form is \(X^2+XY+2Y^2\), of discriminant \(-7\). At every prime in the stated range the positive count gives a square parameter of trace \(12\).
\end{proof}

\begin{proof}[Completion of the proof of Theorem~\ref{th:main}]
Section~2 leaves the primes \(p>7\) with \(p\equiv3\pmod8\). At every such prime \(p\ge43\), Proposition~\ref{prop:twelve} contradicts the absolute trace bound of Lemmas~\ref{lem:quartic} and \ref{lem:trace}.

The remaining candidates above \(7\) are \(11\) and \(19\). At \(p=11\), take \(r=2\), the four-consecutive-arguments test of \cite[Appendix~B]{K}. The squares modulo 11 are \(1,3,4,5,9\). The quartic is zero at \(x=0,8,9,10\); for \(x=1,\ldots,7\) its characters in order are
\[
                         -1,\ -1,\ -1,\ +1,\ -1,\ -1,\ -1.
\]
Thus \(1+T_2=-4\). But \(\chi(2)=-1\) and \(\chi(1)=1\) give \(M_2=+4\). This contradicts the signed identity in Lemma~\ref{lem:quartic}; taking absolute values alone would lose the obstruction.

For comparison, at \(p=19\) the same lag again requires \(M_2=4\). This time \(t(t-1)(t-4)\) has six nonzero square values, counted with multiplicity as \(t\) varies, and three zeros. Thus \(\#E_4(\mathbb F_{19})=1+2\cdot6+3=16\), giving trace \(20-16=4\).

At \(p=3\) there is no lag outside \(\{0,\pm1\}\), and the vector \((2,e^{\ii\pi/3},e^{-\ii\pi/3})/\sqrt6\) is the three-dimensional example in \cite[Section~4]{K}. At \(p=7\) we have \(\chi(2)=1\), so the phase reduction used in Section~\ref{sec:chars} does not apply. In dimensions 7 and 19, Khatirinejad \cite[Theorem~4.3]{K} verified that Appleby's constructions \cite{A} are argument Legendre fiducials. This proves both directions.
\end{proof}

\paragraph{Acknowledgments.}
We thank Markus Grassl for suggesting that we explain the proof in more detail for readers in mathematics and quantum information. In response, we expanded the derivations and added a worked example in dimension \(43\).

\paragraph{Author contributions and use of generative AI.}
Runze Yu and Zhiyuan Wang provided the key ideas for deriving the shifted quartic character-sum identity from the SIC equations and for relating the resulting character sums to Frobenius traces of Legendre elliptic curves. OpenAI Codex was used to develop these ideas into a detailed proof, carry out and check algebraic derivations, search and cross-check references, draft and revise the manuscript, and write and run the verification scripts and the Lean 4 supplement. The Lean supplement verifies selected algebraic steps and the signed calculation at \(p=11\).

\end{document}